\documentclass[aps,prb,twocolumn,superscriptaddress,groupedaddress,amsmath,amssymb]{revtex4-2}
\usepackage{ulem}

\usepackage{graphicx, color}
\usepackage{float}
\usepackage{dcolumn}
\usepackage{bm}
\usepackage{color}

\begin{document}

\title{Possible unconventional superconductivity originating from hidden ladders in Sr$_3M_2$O$_5$Cl$_2$ ($M=$V, Nb)}
\author{
Daiki Kudo$^1$,
Masayuki Ochi$^{1,2,3}$,
and Kazuhiko Kuroki$^1$
}
\affiliation{
$^1$Department of Physics, The University of Osaka, Toyonaka, Osaka 560-0043, Japan\\
$^2$Forefront Research Center, The University of Osaka, Toyonaka, Osaka 560-0043, Japan\\
$^3$RIKEN Center for Computational Science, Wako,
Saitama 351-0198, Japan
}
\date{\today}
\begin{abstract}
We propose bilayer oxychlorides Sr$_3M_2$O$_5$Cl$_2$ ($M=$V, Nb) as candidates for materials where $d_{xz}/d_{yz}$ bands form two-leg-ladder-like electronic structures, favorable for interlayer pairing superconductivity. Previously, we identified such an electronic structure in Sr$_3$Mo$_2$O$_7$ as ``hidden ladders'', but superconductivity has yet to be observed in this material. In the present oxychlorides, the strong one-dimensionality of the $d_{xz}/d_{yz}$ bands in Sr$_3$Mo$_2$O$_7$, which we speculate might favor density waves over superconductivity, is reduced by hybridization between different $d$ orbitals due to the enhanced asymmetry between inner and outer apical anions. Despite the reduced one-dimensionality, our analysis shows that the hidden ladder mechanism still works, and these oxychlorides exhibit a strong tendency towards superconductivity. The deformation of the crystal structure also results in a reduction of the nearest neighbor distance between transition metal atoms in adjacent layers, which is found to enhance $t_{\rm rung}/t_{\rm leg}$ of the $d_{xz}/d_{yz}$ orbitals in  Sr$_3$V$_2$O$_5$Cl$_2$, an effect also favorable for superconductivity. 
\end{abstract}
\maketitle

\section{Introduction}
The search for superconductivity in materials with ladder-type lattice structures has a long history. The seminal proposal by Rice and Dagotto in the 1990's stimulated intensive experimental as well as theoretical studies~\cite{RiceDagotto}. For two-leg ladder systems in particular, the presence of the spin gap in the magnetic excitation is considered to be favorable for spin-singlet-pairing unconventional superconductivity, provided that the material can be made metallic. A cuprate SrCu$_2$O$_3$~\cite{Hiroi_1994} is a typical two-leg-ladder material, but it is known to be Mott insulating and difficult to dope carriers. In (Sr,Ca)$_{14}$Cu$_{24}$O$_{41}$, which comprises stacked two-leg ladder and chain structures, superconductivity was found under pressure~\cite{Akimitsu_1996}, where carriers are considered to be self-doped from the chains into the ladders.

 Theoretically, there are several possible ways to enhance superconductivity in two-leg ladder systems. One way is to enhance the coupling between the chains, which results in a strong spin-singlet formation~\cite{Dagotto_1992}. From a band structure viewpoint, enhancing the electron hopping between the chains (within the rungs), $t_{\rm rung}$, with respect to the hopping in the leg direction, $t_{\rm leg}$,  is favorable for superconductivity because this results in an  enhancement of finite-energy spin fluctuations owing to the large bonding-antibonding band splitting, where one of the bands becomes incipient, i.e., barely touches the Fermi level when the system is nearly half filled~\cite{Matsumoto_2018}. A two-dimensional version of the present argument also holds: bilayer Hubbard model with strong interlayer coupling have been predicted to exhibit high $T_c$ $s_{\pm}$-wave  superconductivity~\cite{Kuroki_2002,Maier_2011,Nomura_2026,Matsumoto_2020}, which has lead us to theoretically study a Ruddlesden-Popper bilayer nickelate La$_3$Ni$_2$O$_7$ as a possible candidate for realizing the bilayer Hubbard model~\cite{Nakata_2017}. Recent experimental discovery of high $T_c$ superconductivity in both pressurized bulk~\cite{H-Sun_2023} and thin films at ambient pressure~\cite{HHwang_2025,Zhuoyu_2025} has revived the interest in not just bilayer systems but also in their one-dimensional version, two-leg ladder systems with large $t_{\rm rung}/t_{\rm leg}$ as well.  

 Another way to enhance superconductivity in ladder systems is to exploit the bonding-antibonding asymmetry in the band width. In fact, the diagonal hopping between the chains naturally leads to a coexistence of wide and narrow bands. It was shown in Ref.~\cite{Kuroki_2005} that superconductivity is strongly enhanced when the Fermi level is set in a manner that the narrow band is incipient. In the case of the ladder-type cuprates, about $30\%$ of electron doping is necessary for such a situation to be realized~\cite{Kuroki_2005,Sakamoto_2020}, which is unfeasible in actual materials.
 
In an effort to search for ladder-type materials where a metallic incipient band situation is realized without doping carriers, we introduced the concept of ``hidden ladders'' in Ref.~\cite{Ogura2017}, where $d_{xz}$ and $d_{yz}$ orbitals electronically form orthogonal ladders in bilayer systems. There we proposed  Ruddlesden-Popper type bilayer oxides  Sr$_3$Mo$_2$O$_7$ and Sr$_3$Cr$_2$O$_7$ as possible candidates, where the electron configuration $d^2$ results in nearly 1/3 band filling of each ladder bands, namely, nearly $30\%$ hole doping from half filling, equivalent to $30\%$ electron doping for $e_g$ bands as in the cuprates. Unfortunately, Sr$_3$Cr$_2$O$_7$  is experimentally known to be an orbital-ordered antiferromagnetic insulator~\cite{Jeanneau2017}.  Sr$_3$Mo$_2$O$_7$ has also been synthesized and was found to be metallic, but superconductivity has yet to be observed~\cite{Kouno_2007}. One possible explanation for the absence of superconductivity in Sr$_3$Mo$_2$O$_7$ is that while metallicity originates from the $d_{xy}$ bands, which does not play a role in the proposed superconducting mechanism, the $d_{xz}$ and $d_{yz}$ bands that electronically form two-leg ladders are nearly purely one-dimensional, where metallicity and hence superconductivity can easily be suppressed by the occurrence of (orbital selective) density waves and/or localization owing to randomness. 

\begin{figure}
  \begin{center}
  \includegraphics[width = 0.6\linewidth]{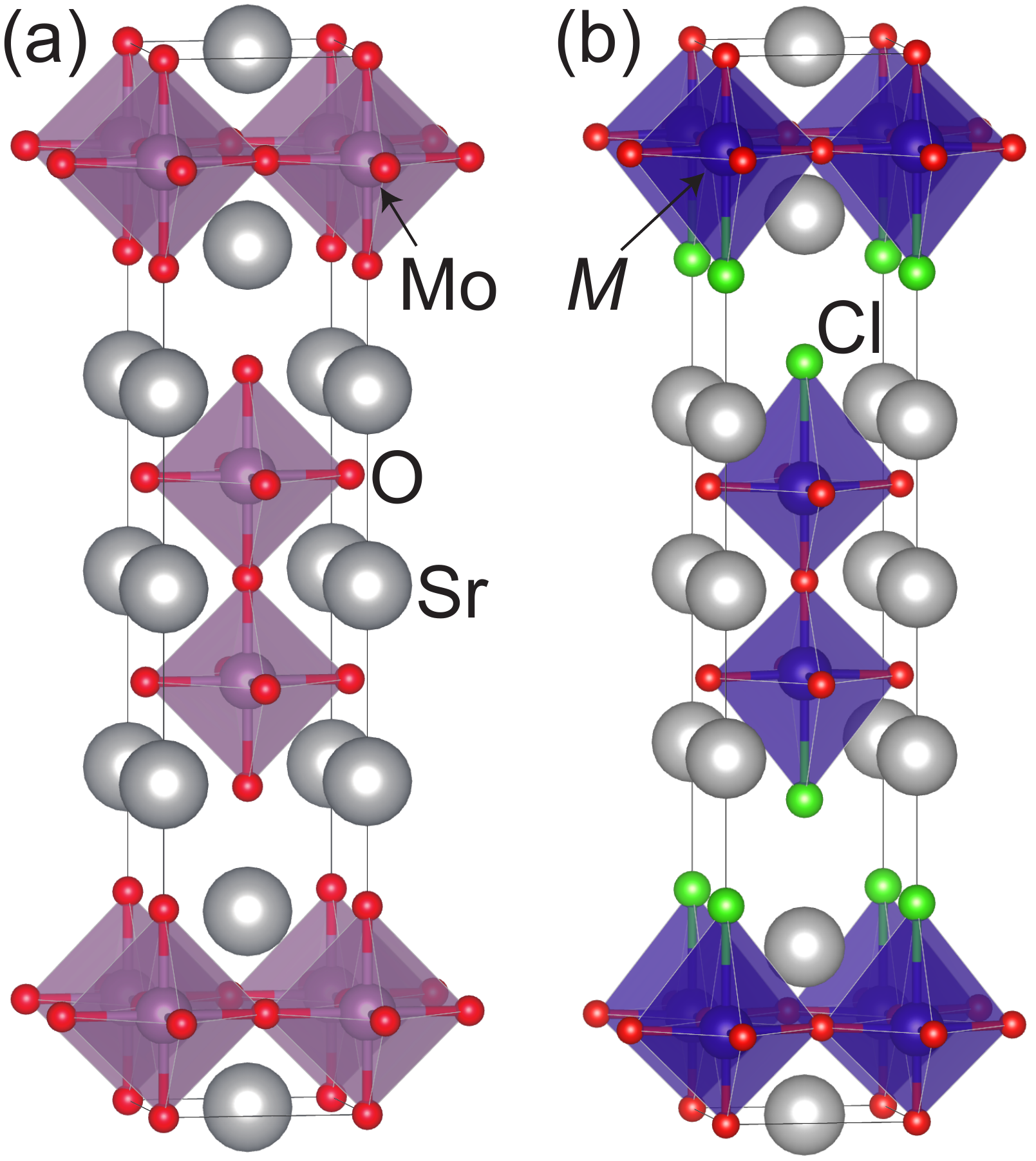}
  \caption{
  Crystal structures of (a) Sr$_3$Mo$_2$O$_7$ and (b) Sr$_3M_2$O$_5$Cl$_2$ ($M=$ V, Nb), depicted using the VESTA software~\cite{vesta}. Gray, pink, red, blue, and green spheres represent Sr, Mo, O, $M$, and Cl atoms, respectively.
  }
  \label{fig:crystal}
  \end{center}
\end{figure}

Given this background, in the present study, we propose bilayer oxychlorides Sr$_3M_2$O$_5$Cl$_2$ ($M=$V, Nb) [see, Fig.~\ref{fig:crystal}] as candidates for materials where the strong one-dimensionality of the $d_{xz}/d_{yz}$ bands is reduced by hybridization between different $d$ orbitals induced due to the enhanced asymmetry between inner and outer apical anions, but can still exhibit a strong tendency towards superconductivity owing to the hidden ladder mechanism. Such hybridization occurs due to the off-centered positioning of the transition metal atoms, which is a consequence of replacing the outer apical oxygens by chlorines. Such a deformation of the crystal structure also results in a reduction of the nearest neighbor distance between transition metal atoms in adjacent layers, which is found to enhance $t_{\rm rung}/t_{\rm leg}$ of the $d_{xz}/d_{yz}$ orbitals in  Sr$_3$V$_2$O$_5$Cl$_2$, an effect also favorable for superconductivity. 

\section{Methods}

We performed first-principles calculations using the projector augmented wave (PAW) method~\cite{blochl1994projector} and the PBEsol exchange-correlation functional~\cite{PBEsol} as implemented in Vienna {\it ab initio} simulation package~\cite{kresse1996efficient,kresse1993ab,kresse1994ab,kresse1996efficiency}.
We used [He]-core PAW potentials for O, [Ne]-core ones for V and Cl, and [Ar]$3d^{10}$-core ones for Sr and Nb.
For all first-principles calculations except phonon calculations, we took a $12\times 12\times 12$ ${\bm k}$ mesh and the plane-wave cutoff energy of 600 eV. The spin-orbit coupling was not included for simplicity.

The crystal structures were optimized until the Hellmann--Feynman force becomes less than 0.01 eV/\AA\ for each atom assuming the $I4/mmm$ space group. 
To check the stability of the tetragonal $I4/mmm$ structure, we calculated the phonon dispersion with the finite displacement method as implemented in the phonopy software~\cite{phonopy1, phonopy2}. A phonon dispersion was calculated for a $3\times 3\times 1$ supercell of the conventional cell using a $4\times 4\times 2$ ${\bm k}$ mesh.

After band-structure calculation, we extracted the Wannier orbitals using the Wannier90 software~\cite{Wannier1,Wannier2,pizzi2020wannier90}.
We extracted some of the $d$ orbitals of transition metal elements as described later.
We constructed a model Hamiltonian by adding the onsite interaction terms to the tight-binding Hamiltonian obtained through Wannierization. We took intraorbital (interorbital) Coulomb interactions $U$ ($U'$), Hund's coupling $J$, and pair hopping $J'$ as the interaction terms.
We assumed the orbital-rotational symmetry, namely, we took the same value of $U$ for all $d$ orbitals preserving the relations $U'=U-2J$ and $J=J'$ as adopted in several studies. We also used a condition $J=U/10$.
We took $U=2.5$ and $3$ eV as typical values.

We adopted fluctuation exchange (FLEX) approximation~\cite{Bickers,Bickers1991} to analyze electron correlation effects for the Hubbard model.
We calculated the self-energy induced by the spin-fluctuation formulated as shown in the literature~\cite{Lichtenstein,mFLEX1,mFLEX2} in a self-consistent calculation.
The real part of the self-energy at the lowest Matsubara frequency, $i\omega_0 = i\pi k_{\mathrm{B}}T$, was subtracted in the same manner as Ref.~\cite{Ikeda_omega0} to maintain the band structure around the Fermi level obtained by first-principles calculations.
Here, $k_{\mathrm{B}}$ and $T$ are the Boltzmann constant and the absolute temperature, respectively.
We used the linearized Eliashberg equation to study the possibility of superconductivity.
The renormalized Green's functions obtained by FLEX were plugged into this equation. Note that the pairing interaction kernel in this equation was obtained from the FLEX Green's function as a purely electronic one (i.e. phonon-mediated pairing interaction was not considered).
Since the eigenvalue $\lambda$ of the Eliashberg equation monotonically increases upon lowering the temperature $T$, and reaches unity at $T=T_{\mathrm{c}}$, 
we adopted $\lambda$ calculated at a fixed temperature, $T=0.01$ eV, as a measure of superconductivity. For convenience, we will call the eigenfunction of the linearized Eliashberg equation at the lowest Matsubara frequency the superconducting gap function. We took a 16$\times$16$\times$2 ${\bm k}$ mesh and $2048\times 2$ Matsubara frequencies for the FLEX calculation.

\section{Results and Discussions}

\subsection{Electronic and phonon band structures\label{sec:band}}

\begin{figure}
  \begin{center}
  \includegraphics[width = \linewidth]{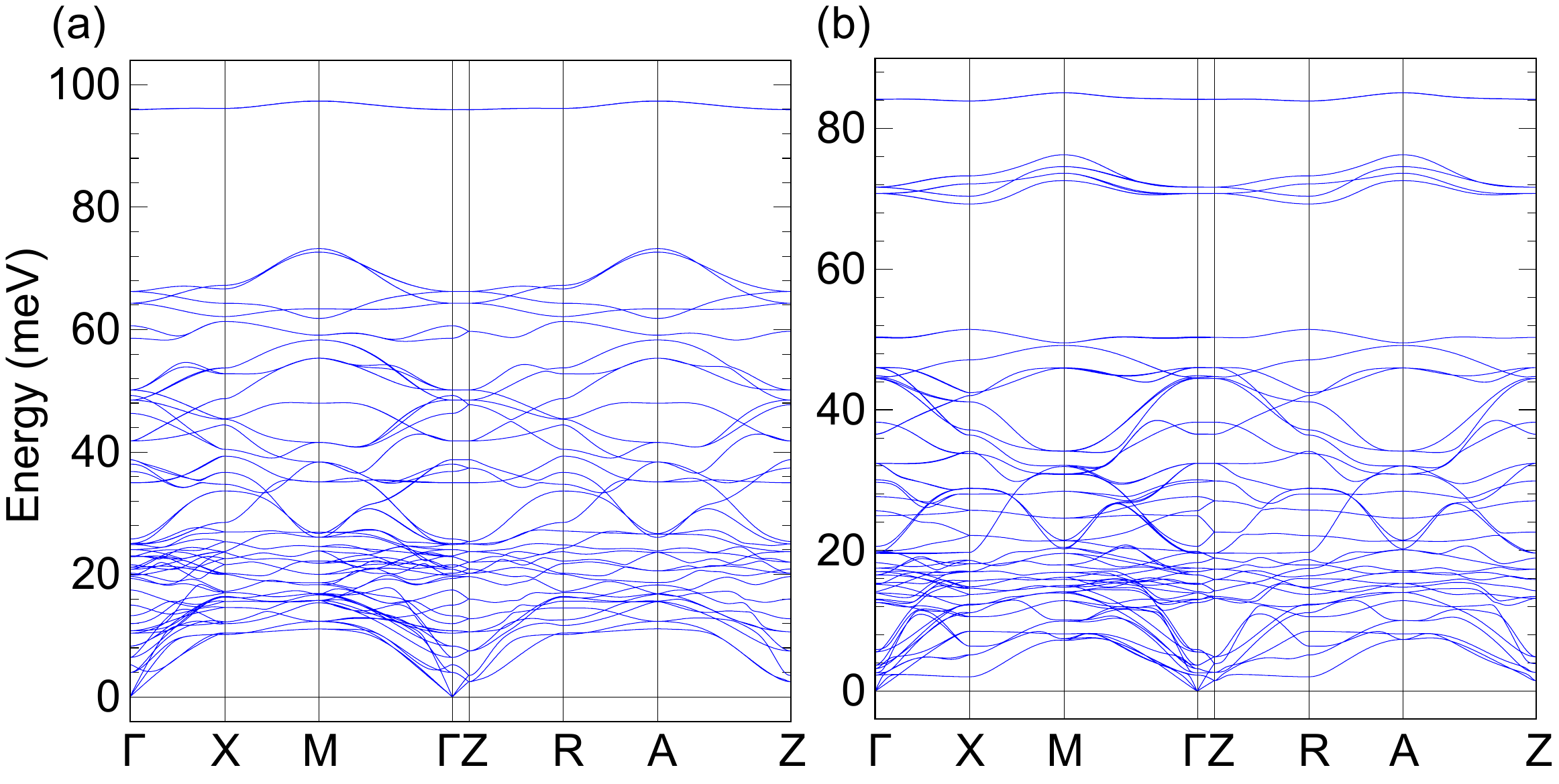}
  \caption{
  Phonon band dispersion of Sr$_3M_2$O$_5$Cl$_2$ with $M=$ (a) V and (b) Nb.
  }
  \label{fig:phonon_Cl}
  \end{center}
\end{figure}

Figure~\ref{fig:phonon_Cl} shows the phonon band dispersion of Sr$_3M_2$O$_5$Cl$_2$ with $M=$ V and Nb.
No imaginary phonon appears there, which indicates the dynamical stability of the $I4/mmm$ structure for these compounds.

\begin{figure}
  \begin{center}
  \includegraphics[width = \linewidth]{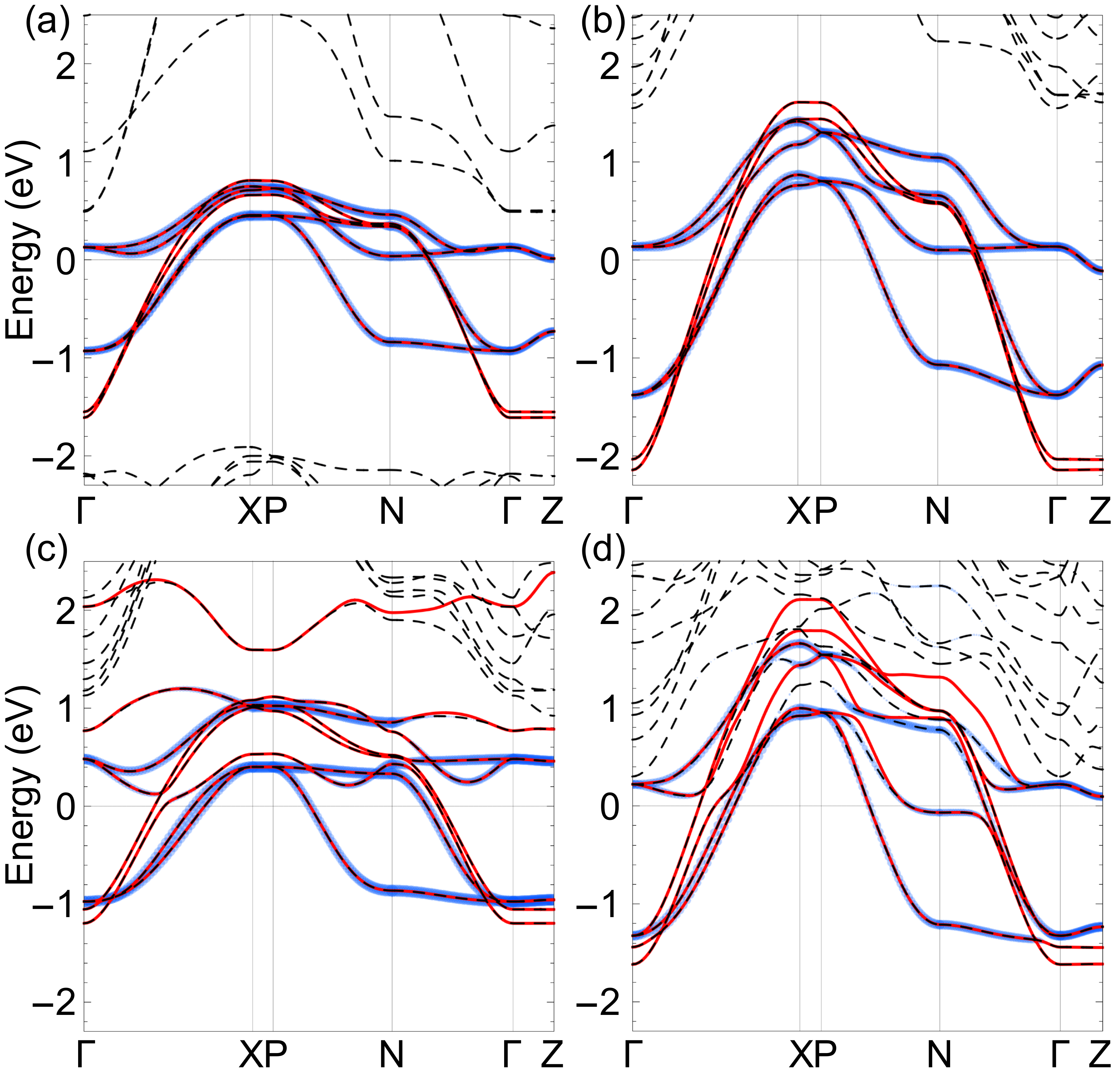}
  \caption{
  Electronic band dispersions of (a) Sr$_3$Cr$_2$O$_7$, (b) Sr$_3$Mo$_2$O$_7$, (c) Sr$_3$V$_2$O$_5$Cl$_2$, and (d) Sr$_3$Nb$_2$O$_5$Cl$_2$. Black dashed and red solid lines represent the band dispersions obtained by first-principles calculations and those obtained for the tight-binding models consisting of Wannier orbitals.
  The $d_{xz/yz}$ orbital weight evaluated in first-principles calculations is shown with blue color.
  }
  \label{fig:band_Cl}
  \end{center}
\end{figure}

The electronic band structures of these compounds are shown as black dashed lines in Fig.~\ref{fig:band_Cl}.
The $d_{xz/yz}$ orbital weight evaluated in first-principles calculations is shown with blue color.
Here, we also show those for Sr$_3$Cr$_2$O$_7$ and Sr$_3$Mo$_2$O$_7$.
Our present calculation does not include the effects of the octahedral deformation possibly related to spin/orbital orderings that was reported for Sr$_3$Cr$_2$O$_7$~\cite{Jeanneau2017}.
Nevertheless, our treatment suffices for comparing Sr$_3$Cr$_2$O$_7$ with other materials to elucidate the role of chlorine, which is the main focus of this study.
In all four compounds, the $d_{xz/yz}$ orbitals constitute a roughly similar band structure, where the $d_{xz}$ ($d_{yz}$) orbital yields a quasi-one-dimensional band dispersion along the $x$ ($y$) direction with a bilayer splitting as discussed in the previous study on Sr$_3$Mo$_2$O$_7$~\cite{Ogura2017}.
We can also see that the Fermi level is located near the narrow-band bottom for the incipient $d_{xz/yz}$ hidden ladders.
To be more precise, the Fermi level is located slightly lower (higher) than the narrow-band bottom for Sr$_3$Mo$_2$O$_7$ and Sr$_3$V$_2$O$_5$Cl$_2$ (Sr$_3$Nb$_2$O$_5$Cl$_2$).

As naturally expected, the width of the $d$ bands is narrower in $3d$ compounds, Sr$_3$Cr$_2$O$_7$ and Sr$_3$V$_2$O$_5$Cl$_2$, than that in $4d$ compounds, Sr$_3$Mo$_2$O$_7$ and Sr$_3$Nb$_2$O$_5$Cl$_2$.
While the $t_{2g}$ orbitals, i.e., the $d_{xy/xz/yz}$ orbitals, form isolated bands in Sr$_3$Cr$_2$O$_7$ and Sr$_3$Mo$_2$O$_7$, they are entangled with other bands in the oxychlorides.
One of the reasons for it is that the $d_{3z^2-r^2}$ orbital energy is lowered by the $M$O$_5$Cl crystal field. Another reason is that the strong asymmetry between the $+z$ and $-z$ directions in that crystal field, which allows strong interorbital hybridization between $t_{2g}$ and $e_g$ ($d_{x^2-y^2}$ and $d_{3z^2-r^2}$) orbitals.
Note that, although the terms $t_{2g}$ and $e_g$ used here are incorrect in a strict manner, we use them for convenience as many studies on transition metal oxides do.

To investigate superconductivity in these systems, we extract Wannier orbitals for these systems.
While a six-orbital model consisting of the $t_{2g}$ orbitals of transition-metal element was extracted for Sr$_3$Cr$_2$O$_7$, Sr$_3$Mo$_2$O$_7$, and Sr$_3$Nb$_2$O$_5$Cl$_2$, we cannot do the same Wannierization for the strongly entangled band dispersion in Sr$_3$V$_2$O$_5$Cl$_2$. Thus, we instead constructed an eight-orbital model consisting of the $t_{2g}$ and $d_{3z^2-r^2}$ orbitals of vanadium for Sr$_3$V$_2$O$_5$Cl$_2$.

Representative hopping parameters are listed on Table~\ref{tab:hopping}.
A small $t_{\mathrm{leg}}$, the nearest-neighbor hoppings along the $x$ ($y$) direction for the $d_{xz}$ ($d_{yz}$) orbitals, in the $3d$ transition metal compounds is consistent with the narrow bandwidth in Fig.~\ref{fig:band_Cl}.
On the other hand, $t_{\mathrm{rung}}$, the interlayer hopping for the $d_{xz/yz}$ is large even in Sr$_3$V$_2$O$_5$Cl$_2$, resulting in an exceptionally large $t_{\rm rung}/t_{\rm leg}$. This is most likely due to a short interlayer V-V distance (3.62 \AA) with a strong in-plane buckling (169.4$^\circ$).
Note that the interlayer distance and the buckling angle are 3.72, 3.95, 3.95 \AA\ and 179.3, 179.8, 176.3$^\circ$ for Sr$_3$Cr$_2$O$_7$, Sr$_3$Mo$_2$O$_7$, and Sr$_3$Nb$_2$O$_5$Cl$_2$, respectively.
The obtained tight-binding model via Wannierization well reproduces the band dispersion near the Fermi energy as shown in Fig.~\ref{fig:band_Cl}.

\begin{table}
\caption{Representative hopping parameters for each compound. $t_{\mathrm{leg}}$ and $t_{\mathrm{rung}}$ denote the nearest-neighbor hoppings along the $x$ and $z$ directions for the $d_{xz}$ orbitals, respectively. $\Delta E = E_{d_{xz/yz}} - E_{d_{xy}}$ is an onsite-energy difference between the $d_{xz/yz}$ and $d_{xy}$ orbitals.}
\label{tab:hopping}
\begin{tabular}{lccc} \hline
    (eV) & $t_{\mathrm{leg}}$ & $t_{\mathrm{rung}}$ & $\Delta E$\\ \hline
   Sr$_3$Cr$_2$O$_7$ & $-0.224$ & $-0.256$ & $0.016$\\
   Sr$_3$Mo$_2$O$_7$ & $-0.375$ & $-0.392$ & $0.024$ \\
   Sr$_3$V$_2$O$_5$Cl$_2$ & $-0.228$ & $-0.453$ & $-0.081$ \\
   Sr$_3$Nb$_2$O$_5$Cl$_2$ & $-0.438$ & $-0.408$ & $-0.322$\\ \hline
\end{tabular}
\end{table}

\subsection{FLEX$+$Eliashberg analysis on superconductivity}

\begin{figure}
  \begin{center}
  \includegraphics[width = \linewidth]{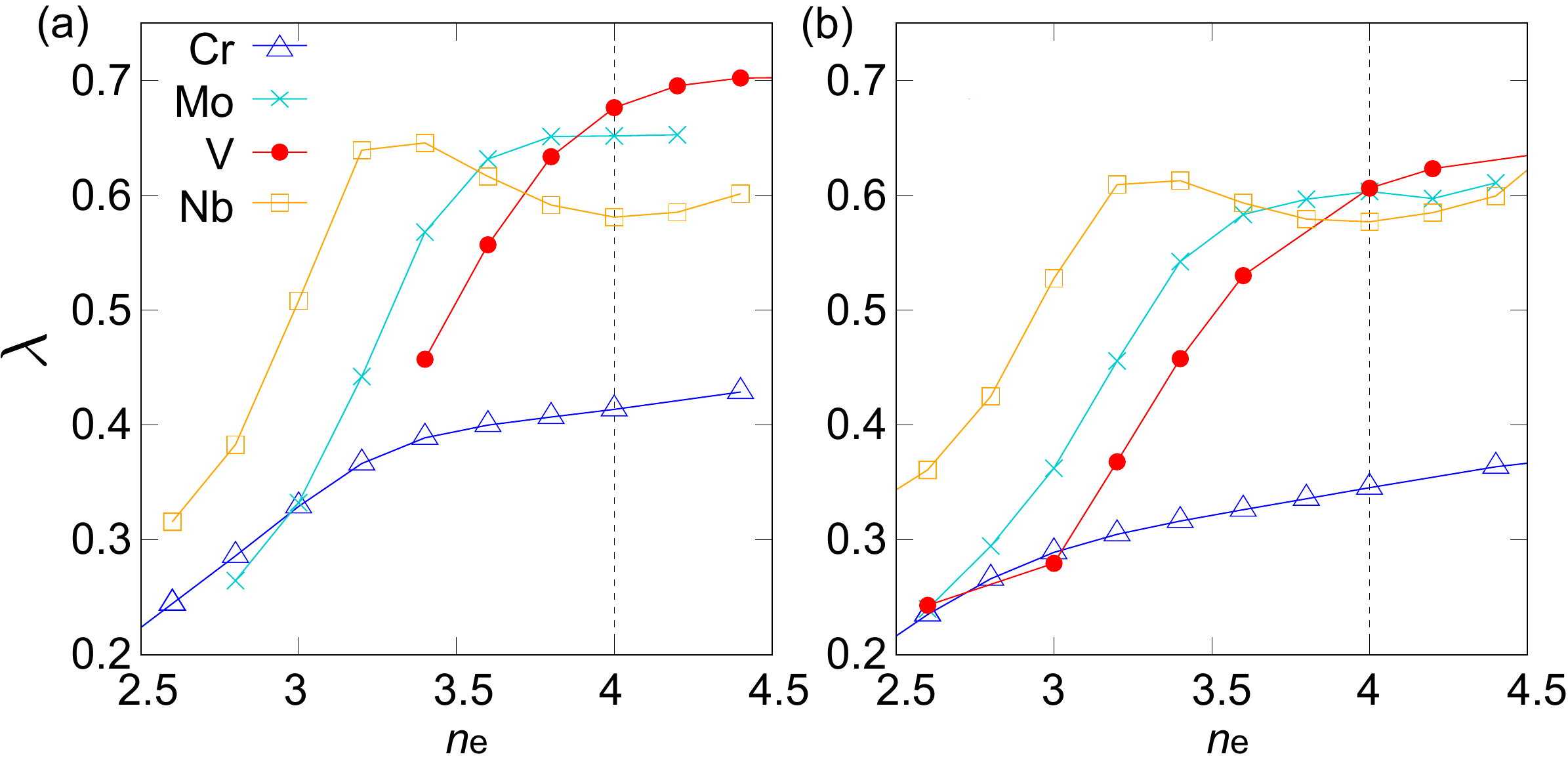}
  \caption{
  Eigenvalues $\lambda$ of the linearized Eliashberg equation plotted against the number of $d$ electrons in the unit cell including two transition metal atoms using (a) $U= 2.5$ eV and (b) $U=3$ eV.
  Blue triangles, light blue crosses, red circles, and orange squares represent calculated results for Sr$_3$Cr$_2$O$_7$, Sr$_3$Mo$_2$O$_7$, Sr$_3$V$_2$O$_5$Cl$_2$, and Sr$_3$Nb$_2$O$_5$Cl$_2$, respectively.
  The vertical line at $n_{\mathrm{e}}=4$ represents the stoichiometric value without carrier doping.
  }
  \label{fig:lambda}
  \end{center}
\end{figure}

In Fig.~\ref{fig:lambda}, eigenvalues $\lambda$ of the linearized Eliashberg equation are plotted against the number of $d$ electrons in the unit cell including two transition metal atoms, $n_{\mathrm{e}}$.
Since we consider both $3d$ and $4d$ transition-metal elements, we compared the cases of $U=2.5$ and $3$ eV to see the effect of the size of the interaction parameters.

First, we discuss the $U$ dependence.
Because of the narrow width of $3d$ bands, $\lambda$ for Sr$_3$Cr$_2$O$_7$ and Sr$_3$V$_2$O$_5$Cl$_2$ decrease by increasing $U$ while $\lambda$ for $4d$ compounds are relatively less affected. 
Despite this difference, a general trend is commonly observed under both conditions.
Thus, we next focus on the difference in these four compounds.

Overall, these four compounds exhibit a similar enhancement in $\lambda$ due to the hidden-ladder structure.
The peak of $\lambda$ is roughly located around the stoichiometric band filling $n_{\mathrm{e}}=4$, but is shifted to some extent depending on the relative position of the Fermi energy in stoichiometry to the narrow band bottom as discussed in Sec.~\ref{sec:band}.
$\lambda$ for Sr$_3$Cr$_2$O$_7$ is the lowest among the four compounds likely  due to its narrow bandwidth and thereby too large $U/t$.
This view is also supported from the fact that $\lambda$ for Sr$_3$Cr$_2$O$_7$ decreases by increasing $U$ as mentioned above.
From this perspective, it is noteworthy that Sr$_3$V$_2$O$_5$Cl$_2$ exhibits a comparable $\lambda$ to those for Sr$_3$Mo$_2$O$_7$ and Sr$_3$Nb$_2$O$_5$Cl$_2$, despite $t_{\rm leg}$ and hence the band widths being  similar to those in Sr$_3$Cr$_2$O$_7$.
This is considered to be due to the large $t_{\mathrm{rung}}$ in Sr$_3$V$_2$O$_5$Cl$_2$ as shown in Table~\ref{tab:hopping}. Namely, as explained in the Introduction, large $t_{\rm rung}/t_{\rm leg}$ enhances superconductivity.

\begin{figure*}
  \begin{center}
  \includegraphics[width = 0.8\linewidth]{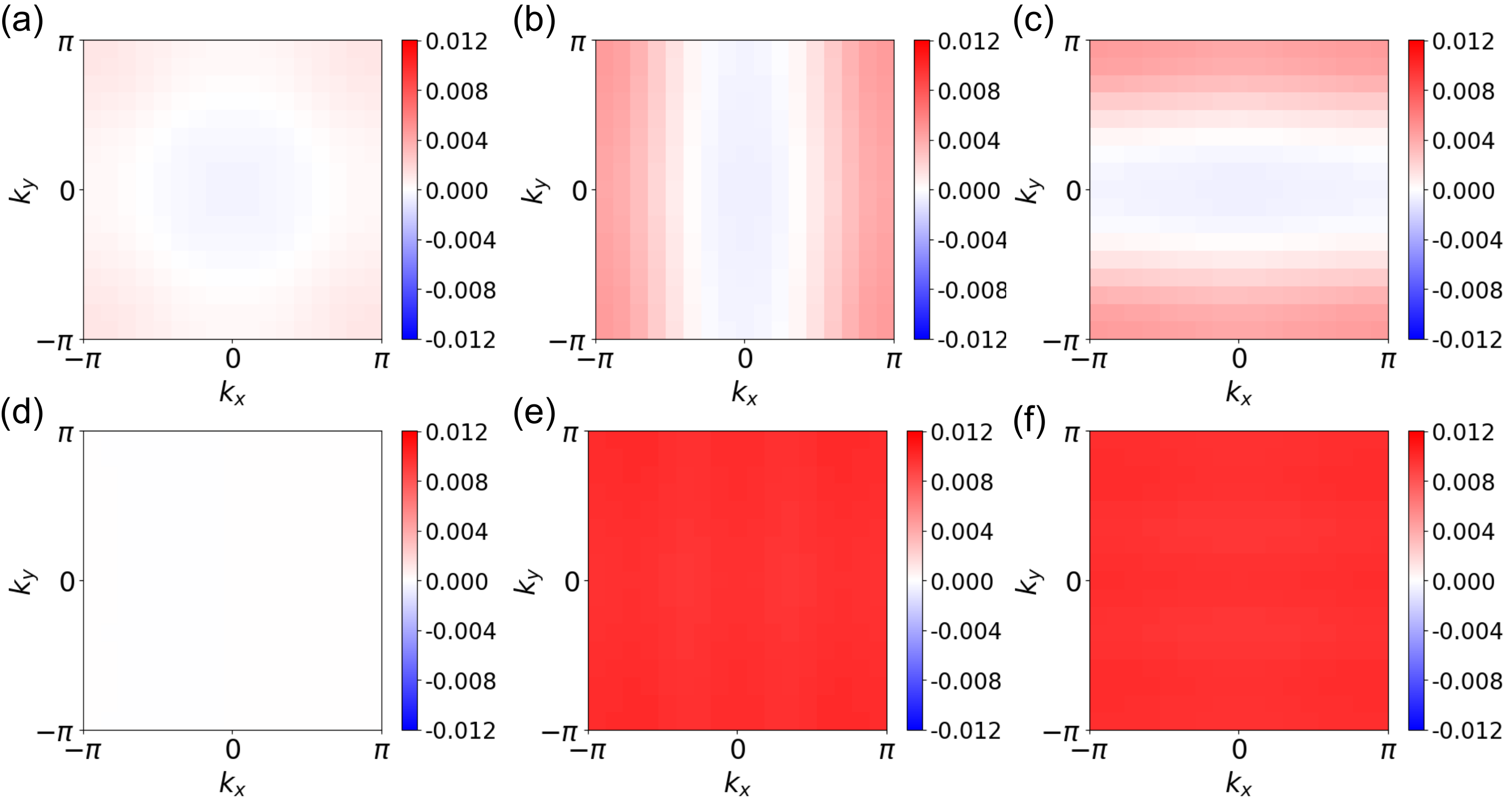}
  \caption{
  Gap function $\Delta(k_x, k_y, k_z=0, i\omega_0)$ for Sr$_3$Mo$_2$O$_7$ calculated with $U=2.5$ eV and $n_{\mathrm{e}}=4$.
  Orbital-diagonal components for the (a) $d_{xy}$, (b) $d_{xz}$, and (c) $d_{yz}$ orbitals and (c)--(f) the inter-layer orbital-off-diagonal components for these orbitals  are shown.
  For example, $\Delta_{25}$ is presented in (d) where indices 2 and 5 denote the $d_{xz}$ orbitals on the top and bottom layers, respectively.
  }
  \label{fig:gap}
  \end{center}
\end{figure*}

Figure~\ref{fig:gap} shows a gap function $\Delta(k_x, k_y, k_z=0, i\omega_0)$ for Sr$_3$Mo$_2$O$_7$ calculated with $U=2.5$ eV and $n_{\mathrm{e}}=4$.
We verified that gap functions obtained for other materials have a similar structure.
Here, the interlayer $d_{xz/yz}$ components are the largest among all the orbital components of the gap function.
It corresponds to a sign change between the bonding and antibonding $d_{xz/yz}$ bands, i.e., $s_{\pm}$-wave pairing superconductivity.
This is a natural consequence of the hidden-ladder structure consisting of the $d_{xz/yz}$ orbitals embedded in the bilayer and the expected inter-rung (inter-layer) Cooper pairing therein.

\section{Conclusion}
We have investigated the electronic structure of Sr$_3M_2$O$_5$Cl$_2$ ($M=$ V, Nb) and pointed out that a hidden-ladder electronic structure of $d_{xz/yz}$ orbitals  is embedded in these material as in Sr$_3$Mo$_2$O$_7$.
In these materials, the strong one-dimensionality of the $d_{xz}/d_{yz}$ bands in Sr$_3$Mo$_2$O$_7$, which we speculate to be a possible cause for the absence of superconductivity, is reduced by hybridization between different $d$ orbitals due to the enhanced asymmetry between inner and outer apical anions. Despite the reduced one-dimensionality, our analysis show that these oxychlorides exhibit a strong tendency towards superconductivity owing to the hidden ladder mechanism.  

Another important consequence of the deformation of the crystal structure is the reduction of the nearest neighbor distance between transition metal atoms in adjacent layers. As seen from the comparison between Sr$_3$Mo$_2$O$_7$ and Sr$_3$Cr$_2$O$_7$, the narrower band width of the $3d$ $t_{2g}$ systems is less favorable for superconductivity compared to $4d$ systems. However, in Sr$_3$V$_2$O$_5$Cl$_2$, we have found that the reduced distance between adjacent layers gives rise to an enhancement of $t_{\rm rung}/t_{\rm leg}$ of the $d_{xz}/d_{yz}$ orbitals, which in turn results in eigenvalues $\lambda$ comparable to or even larger than its $4d$ counterpart Sr$_3$Nb$_2$O$_5$Cl$_2$. Combined with the reduced one-dimensionality of the $d_{xz}/d_{yz}$ bands, Sr$_3$V$_2$O$_5$Cl$_2$ can be considered as a promising candidate for $3d$ materials realizing the hidden-ladder-driven superconductivity. 

\section*{Acknowledgments}
This study was supported by JST K Program Grant No. JPMJKP25Z3, JPSJ KAKENHI Grant No.~JP24K01333, No.~JP25K08457, No.~JP25K00959, No.~JP25H01252, and No~JP26K08179.
The computing resource was supported by the supercomputer system in the Institute for Solid State Physics, the University of Tokyo.

\bibliography{references}

\begin{thebibliography}{36}%
\makeatletter
\providecommand \@ifxundefined [1]{%
 \@ifx{#1\undefined}
}%
\providecommand \@ifnum [1]{%
 \ifnum #1\expandafter \@firstoftwo
 \else \expandafter \@secondoftwo
 \fi
}%
\providecommand \@ifx [1]{%
 \ifx #1\expandafter \@firstoftwo
 \else \expandafter \@secondoftwo
 \fi
}%
\providecommand \natexlab [1]{#1}%
\providecommand \enquote  [1]{``#1''}%
\providecommand \bibnamefont  [1]{#1}%
\providecommand \bibfnamefont [1]{#1}%
\providecommand \citenamefont [1]{#1}%
\providecommand \href@noop [0]{\@secondoftwo}%
\providecommand \href [0]{\begingroup \@sanitize@url \@href}%
\providecommand \@href[1]{\@@startlink{#1}\@@href}%
\providecommand \@@href[1]{\endgroup#1\@@endlink}%
\providecommand \@sanitize@url [0]{\catcode `\\12\catcode `\$12\catcode `\&12\catcode `\#12\catcode `\^12\catcode `\_12\catcode `\%12\relax}%
\providecommand \@@startlink[1]{}%
\providecommand \@@endlink[0]{}%
\providecommand \url  [0]{\begingroup\@sanitize@url \@url }%
\providecommand \@url [1]{\endgroup\@href {#1}{\urlprefix }}%
\providecommand \urlprefix  [0]{URL }%
\providecommand \Eprint [0]{\href }%
\providecommand \doibase [0]{https://doi.org/}%
\providecommand \selectlanguage [0]{\@gobble}%
\providecommand \bibinfo  [0]{\@secondoftwo}%
\providecommand \bibfield  [0]{\@secondoftwo}%
\providecommand \translation [1]{[#1]}%
\providecommand \BibitemOpen [0]{}%
\providecommand \bibitemStop [0]{}%
\providecommand \bibitemNoStop [0]{.\EOS\space}%
\providecommand \EOS [0]{\spacefactor3000\relax}%
\providecommand \BibitemShut  [1]{\csname bibitem#1\endcsname}%
\let\auto@bib@innerbib\@empty
%</preamble>
\bibitem [{\citenamefont {Rice}\ and\ \citenamefont {Dagotto}(1996)}]{RiceDagotto}%
  \BibitemOpen
  \bibfield  {author} {\bibinfo {author} {\bibfnamefont {T.}~\bibnamefont {Rice}}\ and\ \bibinfo {author} {\bibfnamefont {E.}~\bibnamefont {Dagotto}},\ }\bibfield  {title} {\bibinfo {title} {Surprises on the way from one- to two-dimensional quantum magnets: The ladder materials},\ }\href@noop {} {\bibfield  {journal} {\bibinfo  {journal} {Science}\ }\textbf {\bibinfo {volume} {271}},\ \bibinfo {pages} {618} (\bibinfo {year} {1996})}\BibitemShut {NoStop}%
\bibitem [{\citenamefont {Azuma}\ \emph {et~al.}(1994)\citenamefont {Azuma}, \citenamefont {Hiroi}, \citenamefont {Takano}, \citenamefont {Ishida},\ and\ \citenamefont {Kitaoka}}]{Hiroi_1994}%
  \BibitemOpen
  \bibfield  {author} {\bibinfo {author} {\bibfnamefont {M.}~\bibnamefont {Azuma}}, \bibinfo {author} {\bibfnamefont {Z.}~\bibnamefont {Hiroi}}, \bibinfo {author} {\bibfnamefont {M.}~\bibnamefont {Takano}}, \bibinfo {author} {\bibfnamefont {K.}~\bibnamefont {Ishida}},\ and\ \bibinfo {author} {\bibfnamefont {Y.}~\bibnamefont {Kitaoka}},\ }\bibfield  {title} {\bibinfo {title} {Observation of a spin gap in {S}r{C}u$_{2}${O}$_{3}$ comprising spin-\textonehalf{} quasi-1{D} two-leg ladders},\ }\href {https://doi.org/10.1103/PhysRevLett.73.3463} {\bibfield  {journal} {\bibinfo  {journal} {Phys. Rev. Lett.}\ }\textbf {\bibinfo {volume} {73}},\ \bibinfo {pages} {3463} (\bibinfo {year} {1994})}\BibitemShut {NoStop}%
\bibitem [{\citenamefont {Uehara}\ \emph {et~al.}(1996)\citenamefont {Uehara}, \citenamefont {Nagata}, \citenamefont {Akimitsu}, \citenamefont {Takahashi}, \citenamefont {M{\^o}ri},\ and\ \citenamefont {Kinoshita}}]{Akimitsu_1996}%
  \BibitemOpen
  \bibfield  {author} {\bibinfo {author} {\bibfnamefont {M.}~\bibnamefont {Uehara}}, \bibinfo {author} {\bibfnamefont {T.}~\bibnamefont {Nagata}}, \bibinfo {author} {\bibfnamefont {J.}~\bibnamefont {Akimitsu}}, \bibinfo {author} {\bibfnamefont {H.}~\bibnamefont {Takahashi}}, \bibinfo {author} {\bibfnamefont {N.}~\bibnamefont {M{\^o}ri}},\ and\ \bibinfo {author} {\bibfnamefont {K.}~\bibnamefont {Kinoshita}},\ }\bibfield  {title} {\bibinfo {title} {Superconductivity in the ladder material {S}r$_{0.4}${C}a$_{13.6}${C}u$_{24}${O}$_{41.84}$},\ }\href {https://doi.org/10.1143/JPSJ.65.2764} {\bibfield  {journal} {\bibinfo  {journal} {J. Phys. Soc. Jpn.}\ }\textbf {\bibinfo {volume} {65}},\ \bibinfo {pages} {2764} (\bibinfo {year} {1996})}\BibitemShut {NoStop}%
\bibitem [{\citenamefont {Dagotto}\ \emph {et~al.}(1992)\citenamefont {Dagotto}, \citenamefont {Riera},\ and\ \citenamefont {Scalapino}}]{Dagotto_1992}%
  \BibitemOpen
  \bibfield  {author} {\bibinfo {author} {\bibfnamefont {E.}~\bibnamefont {Dagotto}}, \bibinfo {author} {\bibfnamefont {J.}~\bibnamefont {Riera}},\ and\ \bibinfo {author} {\bibfnamefont {D.}~\bibnamefont {Scalapino}},\ }\bibfield  {title} {\bibinfo {title} {Superconductivity in ladders and coupled planes},\ }\href {https://doi.org/10.1103/PhysRevB.45.5744} {\bibfield  {journal} {\bibinfo  {journal} {Phys. Rev. B}\ }\textbf {\bibinfo {volume} {45}},\ \bibinfo {pages} {5744(R)} (\bibinfo {year} {1992})}\BibitemShut {NoStop}%
\bibitem [{\citenamefont {Matsumoto}\ \emph {et~al.}(2018)\citenamefont {Matsumoto}, \citenamefont {Ogura},\ and\ \citenamefont {Kuroki}}]{Matsumoto_2018}%
  \BibitemOpen
  \bibfield  {author} {\bibinfo {author} {\bibfnamefont {K.}~\bibnamefont {Matsumoto}}, \bibinfo {author} {\bibfnamefont {D.}~\bibnamefont {Ogura}},\ and\ \bibinfo {author} {\bibfnamefont {K.}~\bibnamefont {Kuroki}},\ }\bibfield  {title} {\bibinfo {title} {Wide applicability of high-${T}_{c}$ pairing originating from coexisting wide and incipient narrow bands in quasi-one-dimensional systems},\ }\href {https://doi.org/10.1103/PhysRevB.97.014516} {\bibfield  {journal} {\bibinfo  {journal} {Phys. Rev. B}\ }\textbf {\bibinfo {volume} {97}},\ \bibinfo {pages} {014516} (\bibinfo {year} {2018})}\BibitemShut {NoStop}%
\bibitem [{\citenamefont {Kuroki}\ \emph {et~al.}(2002)\citenamefont {Kuroki}, \citenamefont {Kimura},\ and\ \citenamefont {Arita}}]{Kuroki_2002}%
  \BibitemOpen
  \bibfield  {author} {\bibinfo {author} {\bibfnamefont {K.}~\bibnamefont {Kuroki}}, \bibinfo {author} {\bibfnamefont {T.}~\bibnamefont {Kimura}},\ and\ \bibinfo {author} {\bibfnamefont {R.}~\bibnamefont {Arita}},\ }\bibfield  {title} {\bibinfo {title} {High-temperature superconductivity in dimer array systems},\ }\href {https://doi.org/10.1103/PhysRevB.66.184508} {\bibfield  {journal} {\bibinfo  {journal} {Phys. Rev. B}\ }\textbf {\bibinfo {volume} {66}},\ \bibinfo {pages} {184508} (\bibinfo {year} {2002})}\BibitemShut {NoStop}%
\bibitem [{\citenamefont {Maier}\ and\ \citenamefont {Scalapino}(2011)}]{Maier_2011}%
  \BibitemOpen
  \bibfield  {author} {\bibinfo {author} {\bibfnamefont {T.~A.}\ \bibnamefont {Maier}}\ and\ \bibinfo {author} {\bibfnamefont {D.~J.}\ \bibnamefont {Scalapino}},\ }\bibfield  {title} {\bibinfo {title} {{Pair structure and the pairing interaction in a bilayer Hubbard model for unconventional superconductivity}},\ }\href {https://doi.org/10.1103/PhysRevB.84.180513} {\bibfield  {journal} {\bibinfo  {journal} {Phys. Rev. B}\ }\textbf {\bibinfo {volume} {84}},\ \bibinfo {pages} {180513} (\bibinfo {year} {2011})}\BibitemShut {NoStop}%
\bibitem [{\citenamefont {Nomura}\ \emph {et~al.}(2025)\citenamefont {Nomura}, \citenamefont {Kitatani}, \citenamefont {Sakai},\ and\ \citenamefont {Arita}}]{Nomura_2026}%
  \BibitemOpen
  \bibfield  {author} {\bibinfo {author} {\bibfnamefont {Y.}~\bibnamefont {Nomura}}, \bibinfo {author} {\bibfnamefont {M.}~\bibnamefont {Kitatani}}, \bibinfo {author} {\bibfnamefont {S.}~\bibnamefont {Sakai}},\ and\ \bibinfo {author} {\bibfnamefont {R.}~\bibnamefont {Arita}},\ }\bibfield  {title} {\bibinfo {title} {Strong-coupling high-${T}_{c}$ superconductivity in doped correlated band insulators},\ }\href {https://doi.org/10.1103/dygc-94fq} {\bibfield  {journal} {\bibinfo  {journal} {Phys. Rev. B}\ }\textbf {\bibinfo {volume} {112}},\ \bibinfo {pages} {L020504} (\bibinfo {year} {2025})}\BibitemShut {NoStop}%
\bibitem [{\citenamefont {Matsumoto}\ \emph {et~al.}(2020)\citenamefont {Matsumoto}, \citenamefont {Ogura},\ and\ \citenamefont {Kuroki}}]{Matsumoto_2020}%
  \BibitemOpen
  \bibfield  {author} {\bibinfo {author} {\bibfnamefont {K.}~\bibnamefont {Matsumoto}}, \bibinfo {author} {\bibfnamefont {D.}~\bibnamefont {Ogura}},\ and\ \bibinfo {author} {\bibfnamefont {K.}~\bibnamefont {Kuroki}},\ }\bibfield  {title} {\bibinfo {title} {{Strongly Enhanced Superconductivity Due to Finite Energy Spin Fluctuations Induced by an Incipient Band: A FLEX Study on the Bilayer Hubbard Model with Vertical and Diagonal Interlayer Hoppings}},\ }\href {https://doi.org/10.7566/JPSJ.89.044709} {\bibfield  {journal} {\bibinfo  {journal} {J. Phys. Soc. Jpn.}\ }\textbf {\bibinfo {volume} {89}},\ \bibinfo {pages} {044709} (\bibinfo {year} {2020})}\BibitemShut {NoStop}%
\bibitem [{\citenamefont {Nakata}\ \emph {et~al.}(2017)\citenamefont {Nakata}, \citenamefont {Ogura}, \citenamefont {Usui},\ and\ \citenamefont {Kuroki}}]{Nakata_2017}%
  \BibitemOpen
  \bibfield  {author} {\bibinfo {author} {\bibfnamefont {M.}~\bibnamefont {Nakata}}, \bibinfo {author} {\bibfnamefont {D.}~\bibnamefont {Ogura}}, \bibinfo {author} {\bibfnamefont {H.}~\bibnamefont {Usui}},\ and\ \bibinfo {author} {\bibfnamefont {K.}~\bibnamefont {Kuroki}},\ }\bibfield  {title} {\bibinfo {title} {{Finite-energy spin fluctuations as a pairing glue in systems with coexisting electron and hole bands}},\ }\href {https://doi.org/10.1103/PhysRevB.95.214509} {\bibfield  {journal} {\bibinfo  {journal} {Phys. Rev. B}\ }\textbf {\bibinfo {volume} {95}},\ \bibinfo {pages} {214509} (\bibinfo {year} {2017})}\BibitemShut {NoStop}%
\bibitem [{\citenamefont {Sun}\ \emph {et~al.}(2023)\citenamefont {Sun}, \citenamefont {Huo}, \citenamefont {Hu}, \citenamefont {Li}, \citenamefont {Liu}, \citenamefont {Han}, \citenamefont {Tang}, \citenamefont {Mao}, \citenamefont {Yang}, \citenamefont {Wang}, \citenamefont {Cheng}, \citenamefont {Yao}, \citenamefont {Zhang},\ and\ \citenamefont {Wang}}]{H-Sun_2023}%
  \BibitemOpen
  \bibfield  {author} {\bibinfo {author} {\bibfnamefont {H.}~\bibnamefont {Sun}}, \bibinfo {author} {\bibfnamefont {M.}~\bibnamefont {Huo}}, \bibinfo {author} {\bibfnamefont {X.}~\bibnamefont {Hu}}, \bibinfo {author} {\bibfnamefont {J.}~\bibnamefont {Li}}, \bibinfo {author} {\bibfnamefont {Z.}~\bibnamefont {Liu}}, \bibinfo {author} {\bibfnamefont {Y.}~\bibnamefont {Han}}, \bibinfo {author} {\bibfnamefont {L.}~\bibnamefont {Tang}}, \bibinfo {author} {\bibfnamefont {Z.}~\bibnamefont {Mao}}, \bibinfo {author} {\bibfnamefont {P.}~\bibnamefont {Yang}}, \bibinfo {author} {\bibfnamefont {B.}~\bibnamefont {Wang}}, \bibinfo {author} {\bibfnamefont {J.}~\bibnamefont {Cheng}}, \bibinfo {author} {\bibfnamefont {D.-X.}\ \bibnamefont {Yao}}, \bibinfo {author} {\bibfnamefont {G.-M.}\ \bibnamefont {Zhang}},\ and\ \bibinfo {author} {\bibfnamefont {M.}~\bibnamefont {Wang}},\ }\bibfield  {title} {\bibinfo {title} {{Signatures of superconductivity near 80~K in a nickelate under high pressure}},\ }\href
  {https://doi.org/10.1038/s41586-023-06408-7} {\bibfield  {journal} {\bibinfo  {journal} {Nature (London)}\ }\textbf {\bibinfo {volume} {621}},\ \bibinfo {pages} {493} (\bibinfo {year} {2023})}\BibitemShut {NoStop}%
\bibitem [{\citenamefont {Ko}\ \emph {et~al.}()\citenamefont {Ko}, \citenamefont {Yu}, \citenamefont {Liu}, \citenamefont {Bhatt}, \citenamefont {Li}, \citenamefont {Thampy}, \citenamefont {Kuo}, \citenamefont {Wang}, \citenamefont {Lee}, \citenamefont {Lee}, \citenamefont {Lee}, \citenamefont {Goodge}, \citenamefont {Muller},\ and\ \citenamefont {Hwang}}]{HHwang_2025}%
  \BibitemOpen
  \bibfield  {author} {\bibinfo {author} {\bibfnamefont {E.~K.}\ \bibnamefont {Ko}}, \bibinfo {author} {\bibfnamefont {Y.}~\bibnamefont {Yu}}, \bibinfo {author} {\bibfnamefont {Y.}~\bibnamefont {Liu}}, \bibinfo {author} {\bibfnamefont {L.}~\bibnamefont {Bhatt}}, \bibinfo {author} {\bibfnamefont {J.}~\bibnamefont {Li}}, \bibinfo {author} {\bibfnamefont {V.}~\bibnamefont {Thampy}}, \bibinfo {author} {\bibfnamefont {C.~T.}\ \bibnamefont {Kuo}}, \bibinfo {author} {\bibfnamefont {B.~Y.}\ \bibnamefont {Wang}}, \bibinfo {author} {\bibfnamefont {Y.}~\bibnamefont {Lee}}, \bibinfo {author} {\bibfnamefont {K.}~\bibnamefont {Lee}}, \bibinfo {author} {\bibfnamefont {J.~S.}\ \bibnamefont {Lee}}, \bibinfo {author} {\bibfnamefont {B.~H.}\ \bibnamefont {Goodge}}, \bibinfo {author} {\bibfnamefont {D.~A.}\ \bibnamefont {Muller}},\ and\ \bibinfo {author} {\bibfnamefont {H.~Y.}\ \bibnamefont {Hwang}},\ }\bibfield  {title} {\bibinfo {title} {Signatures of ambient pressure superconductivity in thin film {L}a$_3${N}i$_2${O}$_7$},\
  }\href@noop {} {\bibfield  {journal} {\bibinfo  {journal} {Nature}\ }\textbf {\bibinfo {volume} {638}},\ \bibinfo {pages} {935^^e2^^80^^93}}\BibitemShut {NoStop}%
\bibitem [{\citenamefont {Zhou}\ \emph {et~al.}()\citenamefont {Zhou}, \citenamefont {Lv}, \citenamefont {Wang}, \citenamefont {Nie}, \citenamefont {Chen}, \citenamefont {Li}, \citenamefont {Huang}, \citenamefont {Chen}, \citenamefont {Sun}, \citenamefont {Xue},\ and\ \citenamefont {Chen}}]{Zhuoyu_2025}%
  \BibitemOpen
  \bibfield  {author} {\bibinfo {author} {\bibfnamefont {G.}~\bibnamefont {Zhou}}, \bibinfo {author} {\bibfnamefont {W.}~\bibnamefont {Lv}}, \bibinfo {author} {\bibfnamefont {H.}~\bibnamefont {Wang}}, \bibinfo {author} {\bibfnamefont {Z.}~\bibnamefont {Nie}}, \bibinfo {author} {\bibfnamefont {Y.}~\bibnamefont {Chen}}, \bibinfo {author} {\bibfnamefont {Y.}~\bibnamefont {Li}}, \bibinfo {author} {\bibfnamefont {H.}~\bibnamefont {Huang}}, \bibinfo {author} {\bibfnamefont {W.~Q.}\ \bibnamefont {Chen}}, \bibinfo {author} {\bibfnamefont {Y.~J.}\ \bibnamefont {Sun}}, \bibinfo {author} {\bibfnamefont {Q.~K.}\ \bibnamefont {Xue}},\ and\ \bibinfo {author} {\bibfnamefont {Z.}~\bibnamefont {Chen}},\ }\bibfield  {title} {\bibinfo {title} {Ambient-pressure superconductivity onset above 40 {K} in ({L}a,{P}r)$_3${N}i$_2${O}$_7$ films},\ }\href@noop {} {\bibfield  {journal} {\bibinfo  {journal} {Nature}\ }\textbf {\bibinfo {volume} {640}},\ \bibinfo {pages} {641^^e2^^80^^93646}}\BibitemShut {NoStop}%
\bibitem [{\citenamefont {Kuroki}\ \emph {et~al.}(2005)\citenamefont {Kuroki}, \citenamefont {Higashida},\ and\ \citenamefont {Arita}}]{Kuroki_2005}%
  \BibitemOpen
  \bibfield  {author} {\bibinfo {author} {\bibfnamefont {K.}~\bibnamefont {Kuroki}}, \bibinfo {author} {\bibfnamefont {T.}~\bibnamefont {Higashida}},\ and\ \bibinfo {author} {\bibfnamefont {R.}~\bibnamefont {Arita}},\ }\bibfield  {title} {\bibinfo {title} {{High-${T}_{c}$ superconductivity due to coexisting wide and narrow bands: A fluctuation exchange study of the Hubbard ladder as a test case}},\ }\href {https://doi.org/10.1103/PhysRevB.72.212509} {\bibfield  {journal} {\bibinfo  {journal} {Phys. Rev. B}\ }\textbf {\bibinfo {volume} {72}},\ \bibinfo {pages} {212509} (\bibinfo {year} {2005})}\BibitemShut {NoStop}%
\bibitem [{\citenamefont {Sakamoto}\ and\ \citenamefont {Kuroki}(2020)}]{Sakamoto_2020}%
  \BibitemOpen
  \bibfield  {author} {\bibinfo {author} {\bibfnamefont {H.}~\bibnamefont {Sakamoto}}\ and\ \bibinfo {author} {\bibfnamefont {K.}~\bibnamefont {Kuroki}},\ }\bibfield  {title} {\bibinfo {title} {Possible enhancement of superconductivity in ladder-type cuprates by longitudinal compression},\ }\href {https://doi.org/10.1103/PhysRevResearch.2.022055} {\bibfield  {journal} {\bibinfo  {journal} {Phys. Rev. Res.}\ }\textbf {\bibinfo {volume} {2}},\ \bibinfo {pages} {022055(R)} (\bibinfo {year} {2020})}\BibitemShut {NoStop}%
\bibitem [{\citenamefont {Ogura}\ \emph {et~al.}(2017)\citenamefont {Ogura}, \citenamefont {Aoki},\ and\ \citenamefont {Kuroki}}]{Ogura2017}%
  \BibitemOpen
  \bibfield  {author} {\bibinfo {author} {\bibfnamefont {D.}~\bibnamefont {Ogura}}, \bibinfo {author} {\bibfnamefont {H.}~\bibnamefont {Aoki}},\ and\ \bibinfo {author} {\bibfnamefont {K.}~\bibnamefont {Kuroki}},\ }\bibfield  {title} {\bibinfo {title} {Possible high-${T}_{c}$ superconductivity due to incipient narrow bands originating from hidden ladders in ruddlesden-popper compounds},\ }\href {https://doi.org/10.1103/PhysRevB.96.184513} {\bibfield  {journal} {\bibinfo  {journal} {Phys. Rev. B}\ }\textbf {\bibinfo {volume} {96}},\ \bibinfo {pages} {184513} (\bibinfo {year} {2017})}\BibitemShut {NoStop}%
\bibitem [{\citenamefont {Jeanneau}\ \emph {et~al.}(2017)\citenamefont {Jeanneau}, \citenamefont {Toulemonde}, \citenamefont {Remenyi}, \citenamefont {Sulpice}, \citenamefont {Colin}, \citenamefont {Nassif}, \citenamefont {Suard}, \citenamefont {Salas~Colera}, \citenamefont {Castro}, \citenamefont {Gay}, \citenamefont {Urdaniz}, \citenamefont {Weht}, \citenamefont {Fevrier}, \citenamefont {Ralko}, \citenamefont {Lacroix}, \citenamefont {Aligia},\ and\ \citenamefont {N\'u\~nez Regueiro}}]{Jeanneau2017}%
  \BibitemOpen
  \bibfield  {author} {\bibinfo {author} {\bibfnamefont {J.}~\bibnamefont {Jeanneau}}, \bibinfo {author} {\bibfnamefont {P.}~\bibnamefont {Toulemonde}}, \bibinfo {author} {\bibfnamefont {G.}~\bibnamefont {Remenyi}}, \bibinfo {author} {\bibfnamefont {A.}~\bibnamefont {Sulpice}}, \bibinfo {author} {\bibfnamefont {C.}~\bibnamefont {Colin}}, \bibinfo {author} {\bibfnamefont {V.}~\bibnamefont {Nassif}}, \bibinfo {author} {\bibfnamefont {E.}~\bibnamefont {Suard}}, \bibinfo {author} {\bibfnamefont {E.}~\bibnamefont {Salas~Colera}}, \bibinfo {author} {\bibfnamefont {G.~R.}\ \bibnamefont {Castro}}, \bibinfo {author} {\bibfnamefont {F.}~\bibnamefont {Gay}}, \bibinfo {author} {\bibfnamefont {C.}~\bibnamefont {Urdaniz}}, \bibinfo {author} {\bibfnamefont {R.}~\bibnamefont {Weht}}, \bibinfo {author} {\bibfnamefont {C.}~\bibnamefont {Fevrier}}, \bibinfo {author} {\bibfnamefont {A.}~\bibnamefont {Ralko}}, \bibinfo {author} {\bibfnamefont {C.}~\bibnamefont {Lacroix}}, \bibinfo {author} {\bibfnamefont {A.~A.}\ \bibnamefont
  {Aligia}},\ and\ \bibinfo {author} {\bibfnamefont {M.}~\bibnamefont {N\'u\~nez Regueiro}},\ }\bibfield  {title} {\bibinfo {title} {Singlet orbital ordering in bilayer {S}r$_{3}${C}r$_{2}${O}$_{7}$},\ }\href {https://doi.org/10.1103/PhysRevLett.118.207207} {\bibfield  {journal} {\bibinfo  {journal} {Phys. Rev. Lett.}\ }\textbf {\bibinfo {volume} {118}},\ \bibinfo {pages} {207207} (\bibinfo {year} {2017})}\BibitemShut {NoStop}%
\bibitem [{\citenamefont {Kouno}\ \emph {et~al.}(2007)\citenamefont {Kouno}, \citenamefont {Shirakawa}, \citenamefont {Nagai}, \citenamefont {Umeyama}, \citenamefont {Tokiwa},\ and\ \citenamefont {Watanabe}}]{Kouno_2007}%
  \BibitemOpen
  \bibfield  {author} {\bibinfo {author} {\bibfnamefont {S.}~\bibnamefont {Kouno}}, \bibinfo {author} {\bibfnamefont {N.}~\bibnamefont {Shirakawa}}, \bibinfo {author} {\bibfnamefont {I.}~\bibnamefont {Nagai}}, \bibinfo {author} {\bibfnamefont {N.}~\bibnamefont {Umeyama}}, \bibinfo {author} {\bibfnamefont {K.}~\bibnamefont {Tokiwa}},\ and\ \bibinfo {author} {\bibfnamefont {T.}~\bibnamefont {Watanabe}},\ }\bibfield  {title} {\bibinfo {title} {The synthesis and characterization of double-layered perovskite {S}r$_3${M}o$_2${O}$_7$},\ }\href {https://doi.org/10.1143/JPSJ.76.094706} {\bibfield  {journal} {\bibinfo  {journal} {J. Phys. Soc. Jpn.}\ }\textbf {\bibinfo {volume} {76}},\ \bibinfo {pages} {094706} (\bibinfo {year} {2007})}\BibitemShut {NoStop}%
\bibitem [{\citenamefont {Momma}\ and\ \citenamefont {Izumi}(2011)}]{vesta}%
  \BibitemOpen
  \bibfield  {author} {\bibinfo {author} {\bibfnamefont {K.}~\bibnamefont {Momma}}\ and\ \bibinfo {author} {\bibfnamefont {F.}~\bibnamefont {Izumi}},\ }\bibfield  {title} {\bibinfo {title} {{{\it VESTA3} for three-dimensional visualization of crystal, volumetric and morphology data}},\ }\href {https://doi.org/10.1107/S0021889811038970} {\bibfield  {journal} {\bibinfo  {journal} {J. Appl. Cryst.}\ }\textbf {\bibinfo {volume} {44}},\ \bibinfo {pages} {1272} (\bibinfo {year} {2011})}\BibitemShut {NoStop}%
\bibitem [{\citenamefont {Bl\"ochl}(1994)}]{blochl1994projector}%
  \BibitemOpen
  \bibfield  {author} {\bibinfo {author} {\bibfnamefont {P.~E.}\ \bibnamefont {Bl\"ochl}},\ }\bibfield  {title} {\bibinfo {title} {Projector augmented-wave method},\ }\href {https://doi.org/10.1103/PhysRevB.50.17953} {\bibfield  {journal} {\bibinfo  {journal} {Phys. Rev. B}\ }\textbf {\bibinfo {volume} {50}},\ \bibinfo {pages} {17953} (\bibinfo {year} {1994})}\BibitemShut {NoStop}%
\bibitem [{\citenamefont {Perdew}\ \emph {et~al.}(2008)\citenamefont {Perdew}, \citenamefont {Ruzsinszky}, \citenamefont {Csonka}, \citenamefont {Vydrov}, \citenamefont {Scuseria}, \citenamefont {Constantin}, \citenamefont {Zhou},\ and\ \citenamefont {Burke}}]{PBEsol}%
  \BibitemOpen
  \bibfield  {author} {\bibinfo {author} {\bibfnamefont {J.~P.}\ \bibnamefont {Perdew}}, \bibinfo {author} {\bibfnamefont {A.}~\bibnamefont {Ruzsinszky}}, \bibinfo {author} {\bibfnamefont {G.~I.}\ \bibnamefont {Csonka}}, \bibinfo {author} {\bibfnamefont {O.~A.}\ \bibnamefont {Vydrov}}, \bibinfo {author} {\bibfnamefont {G.~E.}\ \bibnamefont {Scuseria}}, \bibinfo {author} {\bibfnamefont {L.~A.}\ \bibnamefont {Constantin}}, \bibinfo {author} {\bibfnamefont {X.}~\bibnamefont {Zhou}},\ and\ \bibinfo {author} {\bibfnamefont {K.}~\bibnamefont {Burke}},\ }\bibfield  {title} {\bibinfo {title} {Restoring the density-gradient expansion for exchange in solids and surfaces},\ }\href {https://doi.org/10.1103/PhysRevLett.100.136406} {\bibfield  {journal} {\bibinfo  {journal} {Phys. Rev. Lett.}\ }\textbf {\bibinfo {volume} {100}},\ \bibinfo {pages} {136406} (\bibinfo {year} {2008})}\BibitemShut {NoStop}%
\bibitem [{\citenamefont {Kresse}\ and\ \citenamefont {Furthm{\"u}ller}(1996{\natexlab{a}})}]{kresse1996efficient}%
  \BibitemOpen
  \bibfield  {author} {\bibinfo {author} {\bibfnamefont {G.}~\bibnamefont {Kresse}}\ and\ \bibinfo {author} {\bibfnamefont {J.}~\bibnamefont {Furthm{\"u}ller}},\ }\bibfield  {title} {\bibinfo {title} {Efficient iterative schemes for ab initio total-energy calculations using a plane-wave basis set},\ }\href {https://doi.org/10.1103/PhysRevB.54.11169} {\bibfield  {journal} {\bibinfo  {journal} {Phys. Rev. B}\ }\textbf {\bibinfo {volume} {54}},\ \bibinfo {pages} {11169} (\bibinfo {year} {1996}{\natexlab{a}})}\BibitemShut {NoStop}%
\bibitem [{\citenamefont {Kresse}\ and\ \citenamefont {Hafner}(1993)}]{kresse1993ab}%
  \BibitemOpen
  \bibfield  {author} {\bibinfo {author} {\bibfnamefont {G.}~\bibnamefont {Kresse}}\ and\ \bibinfo {author} {\bibfnamefont {J.}~\bibnamefont {Hafner}},\ }\bibfield  {title} {\bibinfo {title} {Ab initio molecular dynamics for liquid metals},\ }\href {https://doi.org/10.1103/PhysRevB.47.558} {\bibfield  {journal} {\bibinfo  {journal} {Phys. Rev. B}\ }\textbf {\bibinfo {volume} {47}},\ \bibinfo {pages} {558(R)} (\bibinfo {year} {1993})}\BibitemShut {NoStop}%
\bibitem [{\citenamefont {Kresse}\ and\ \citenamefont {Hafner}(1994)}]{kresse1994ab}%
  \BibitemOpen
  \bibfield  {author} {\bibinfo {author} {\bibfnamefont {G.}~\bibnamefont {Kresse}}\ and\ \bibinfo {author} {\bibfnamefont {J.}~\bibnamefont {Hafner}},\ }\bibfield  {title} {\bibinfo {title} {Ab initio molecular-dynamics simulation of the liquid-metal--amorphous-semiconductor transition in germanium},\ }\href {https://doi.org/10.1103/PhysRevB.49.14251} {\bibfield  {journal} {\bibinfo  {journal} {Phys. Rev. B}\ }\textbf {\bibinfo {volume} {49}},\ \bibinfo {pages} {14251} (\bibinfo {year} {1994})}\BibitemShut {NoStop}%
\bibitem [{\citenamefont {Kresse}\ and\ \citenamefont {Furthm{\"u}ller}(1996{\natexlab{b}})}]{kresse1996efficiency}%
  \BibitemOpen
  \bibfield  {author} {\bibinfo {author} {\bibfnamefont {G.}~\bibnamefont {Kresse}}\ and\ \bibinfo {author} {\bibfnamefont {J.}~\bibnamefont {Furthm{\"u}ller}},\ }\bibfield  {title} {\bibinfo {title} {Efficiency of ab-initio total energy calculations for metals and semiconductors using a plane-wave basis set},\ }\href {https://doi.org/10.1016/0927-0256(96)00008-0} {\bibfield  {journal} {\bibinfo  {journal} {Comput. Mater. Sci.}\ }\textbf {\bibinfo {volume} {6}},\ \bibinfo {pages} {15} (\bibinfo {year} {1996}{\natexlab{b}})}\BibitemShut {NoStop}%
\bibitem [{\citenamefont {Togo}\ \emph {et~al.}(2023)\citenamefont {Togo}, \citenamefont {Chaput}, \citenamefont {Tadano},\ and\ \citenamefont {Tanaka}}]{phonopy1}%
  \BibitemOpen
  \bibfield  {author} {\bibinfo {author} {\bibfnamefont {A.}~\bibnamefont {Togo}}, \bibinfo {author} {\bibfnamefont {L.}~\bibnamefont {Chaput}}, \bibinfo {author} {\bibfnamefont {T.}~\bibnamefont {Tadano}},\ and\ \bibinfo {author} {\bibfnamefont {I.}~\bibnamefont {Tanaka}},\ }\bibfield  {title} {\bibinfo {title} {Implementation strategies in phonopy and phono3py},\ }\href {https://doi.org/10.1088/1361-648X/acd831} {\bibfield  {journal} {\bibinfo  {journal} {J. Phys. Condens. Matter}\ }\textbf {\bibinfo {volume} {35}},\ \bibinfo {pages} {353001} (\bibinfo {year} {2023})}\BibitemShut {NoStop}%
\bibitem [{\citenamefont {Togo}(2023)}]{phonopy2}%
  \BibitemOpen
  \bibfield  {author} {\bibinfo {author} {\bibfnamefont {A.}~\bibnamefont {Togo}},\ }\bibfield  {title} {\bibinfo {title} {First-principles phonon calculations with phonopy and phono3py},\ }\href@noop {} {\bibfield  {journal} {\bibinfo  {journal} {J. Phys. Soc. Jpn.}\ }\textbf {\bibinfo {volume} {92}},\ \bibinfo {pages} {012001} (\bibinfo {year} {2023})}\BibitemShut {NoStop}%
\bibitem [{\citenamefont {Marzari}\ and\ \citenamefont {Vanderbilt}(1997)}]{Wannier1}%
  \BibitemOpen
  \bibfield  {author} {\bibinfo {author} {\bibfnamefont {N.}~\bibnamefont {Marzari}}\ and\ \bibinfo {author} {\bibfnamefont {D.}~\bibnamefont {Vanderbilt}},\ }\bibfield  {title} {\bibinfo {title} {Maximally localized generalized {W}annier functions for composite energy bands},\ }\href {https://doi.org/10.1103/PhysRevB.56.12847} {\bibfield  {journal} {\bibinfo  {journal} {Phys. Rev. B}\ }\textbf {\bibinfo {volume} {56}},\ \bibinfo {pages} {12847} (\bibinfo {year} {1997})}\BibitemShut {NoStop}%
\bibitem [{\citenamefont {Souza}\ \emph {et~al.}(2001)\citenamefont {Souza}, \citenamefont {Marzari},\ and\ \citenamefont {Vanderbilt}}]{Wannier2}%
  \BibitemOpen
  \bibfield  {author} {\bibinfo {author} {\bibfnamefont {I.}~\bibnamefont {Souza}}, \bibinfo {author} {\bibfnamefont {N.}~\bibnamefont {Marzari}},\ and\ \bibinfo {author} {\bibfnamefont {D.}~\bibnamefont {Vanderbilt}},\ }\bibfield  {title} {\bibinfo {title} {Maximally localized {W}annier functions for entangled energy bands},\ }\href {https://doi.org/10.1103/PhysRevB.65.035109} {\bibfield  {journal} {\bibinfo  {journal} {Phys. Rev. B}\ }\textbf {\bibinfo {volume} {65}},\ \bibinfo {pages} {035109} (\bibinfo {year} {2001})}\BibitemShut {NoStop}%
\bibitem [{\citenamefont {Pizzi}\ \emph {et~al.}(2020)\citenamefont {Pizzi}, \citenamefont {Vitale}, \citenamefont {Arita}, \citenamefont {Bl{\"u}gel}, \citenamefont {Freimuth}, \citenamefont {G{\'e}ranton}, \citenamefont {Gibertini}, \citenamefont {Gresch}, \citenamefont {Johnson}, \citenamefont {Koretsune} \emph {et~al.}}]{pizzi2020wannier90}%
  \BibitemOpen
  \bibfield  {author} {\bibinfo {author} {\bibfnamefont {G.}~\bibnamefont {Pizzi}}, \bibinfo {author} {\bibfnamefont {V.}~\bibnamefont {Vitale}}, \bibinfo {author} {\bibfnamefont {R.}~\bibnamefont {Arita}}, \bibinfo {author} {\bibfnamefont {S.}~\bibnamefont {Bl{\"u}gel}}, \bibinfo {author} {\bibfnamefont {F.}~\bibnamefont {Freimuth}}, \bibinfo {author} {\bibfnamefont {G.}~\bibnamefont {G{\'e}ranton}}, \bibinfo {author} {\bibfnamefont {M.}~\bibnamefont {Gibertini}}, \bibinfo {author} {\bibfnamefont {D.}~\bibnamefont {Gresch}}, \bibinfo {author} {\bibfnamefont {C.}~\bibnamefont {Johnson}}, \bibinfo {author} {\bibfnamefont {T.}~\bibnamefont {Koretsune}}, \emph {et~al.},\ }\bibfield  {title} {\bibinfo {title} {Wannier90 as a community code: new features and applications},\ }\href {https://doi.org/10.1088/1361-648X/ab51ff} {\bibfield  {journal} {\bibinfo  {journal} {J. Phys.: Cond. Matter}\ }\textbf {\bibinfo {volume} {32}},\ \bibinfo {pages} {165902} (\bibinfo {year} {2020})}\BibitemShut {NoStop}%
\bibitem [{\citenamefont {Bickers}\ \emph {et~al.}(1989)\citenamefont {Bickers}, \citenamefont {Scalapino},\ and\ \citenamefont {White}}]{Bickers}%
  \BibitemOpen
  \bibfield  {author} {\bibinfo {author} {\bibfnamefont {N.~E.}\ \bibnamefont {Bickers}}, \bibinfo {author} {\bibfnamefont {D.~J.}\ \bibnamefont {Scalapino}},\ and\ \bibinfo {author} {\bibfnamefont {S.~R.}\ \bibnamefont {White}},\ }\bibfield  {title} {\bibinfo {title} {Conserving approximations for strongly correlated electron systems: {B}ethe-{S}alpeter equation and dynamics for the two-dimensional {H}ubbard model},\ }\href {https://doi.org/10.1103/PhysRevLett.62.961} {\bibfield  {journal} {\bibinfo  {journal} {Phys. Rev. Lett.}\ }\textbf {\bibinfo {volume} {62}},\ \bibinfo {pages} {961} (\bibinfo {year} {1989})}\BibitemShut {NoStop}%
\bibitem [{\citenamefont {Bickers}\ and\ \citenamefont {White}(1991)}]{Bickers1991}%
  \BibitemOpen
  \bibfield  {author} {\bibinfo {author} {\bibfnamefont {N.~E.}\ \bibnamefont {Bickers}}\ and\ \bibinfo {author} {\bibfnamefont {S.~R.}\ \bibnamefont {White}},\ }\bibfield  {title} {\bibinfo {title} {Conserving approximations for strongly fluctuating electron systems. {II}. {N}umerical results and parquet extension},\ }\href {https://doi.org/10.1103/PhysRevB.43.8044} {\bibfield  {journal} {\bibinfo  {journal} {Phys. Rev. B}\ }\textbf {\bibinfo {volume} {43}},\ \bibinfo {pages} {8044} (\bibinfo {year} {1991})}\BibitemShut {NoStop}%
\bibitem [{\citenamefont {Lichtenstein}\ and\ \citenamefont {Katsnelson}(1998)}]{Lichtenstein}%
  \BibitemOpen
  \bibfield  {author} {\bibinfo {author} {\bibfnamefont {A.~I.}\ \bibnamefont {Lichtenstein}}\ and\ \bibinfo {author} {\bibfnamefont {M.~I.}\ \bibnamefont {Katsnelson}},\ }\bibfield  {title} {\bibinfo {title} {Ab initio calculations of quasiparticle band structure in correlated systems: {LDA}++ approach},\ }\href {http://journals.aps.org/prb/abstract/10.1103/PhysRevB.57.6884} {\bibfield  {journal} {\bibinfo  {journal} {Phys. Rev. B}\ }\textbf {\bibinfo {volume} {57}},\ \bibinfo {pages} {6884} (\bibinfo {year} {1998})}\BibitemShut {NoStop}%
\bibitem [{\citenamefont {Yada}\ and\ \citenamefont {Kontani}(2005)}]{mFLEX1}%
  \BibitemOpen
  \bibfield  {author} {\bibinfo {author} {\bibfnamefont {K.}~\bibnamefont {Yada}}\ and\ \bibinfo {author} {\bibfnamefont {H.}~\bibnamefont {Kontani}},\ }\bibfield  {title} {\bibinfo {title} {Origin of weak pseudogap behaviors in {Na}$_{0.35}${CoO}$_2$: Absence of small hole pockets},\ }\href {https://doi.org/10.1143/JPSJ.74.2161} {\bibfield  {journal} {\bibinfo  {journal} {J. Phys. Soc. Jpn.}\ }\textbf {\bibinfo {volume} {74}},\ \bibinfo {pages} {2161} (\bibinfo {year} {2005})}\BibitemShut {NoStop}%
\bibitem [{\citenamefont {Mochizuki}\ \emph {et~al.}(2005)\citenamefont {Mochizuki}, \citenamefont {Yanase},\ and\ \citenamefont {Ogata}}]{mFLEX2}%
  \BibitemOpen
  \bibfield  {author} {\bibinfo {author} {\bibfnamefont {M.}~\bibnamefont {Mochizuki}}, \bibinfo {author} {\bibfnamefont {Y.}~\bibnamefont {Yanase}},\ and\ \bibinfo {author} {\bibfnamefont {M.}~\bibnamefont {Ogata}},\ }\bibfield  {title} {\bibinfo {title} {Ferromagnetic fluctuation and possible triplet superconductivity in {Na}$_{x}${CoO}$_2 \cdot y${H}$_2${O}: Fluctuation-exchange study of the multiorbital {H}ubbard model},\ }\href {https://doi.org/10.1103/PhysRevLett.94.147005} {\bibfield  {journal} {\bibinfo  {journal} {Phys. Rev. Lett.}\ }\textbf {\bibinfo {volume} {94}},\ \bibinfo {pages} {147005} (\bibinfo {year} {2005})}\BibitemShut {NoStop}%
\bibitem [{\citenamefont {Ikeda}\ \emph {et~al.}(2010)\citenamefont {Ikeda}, \citenamefont {Arita},\ and\ \citenamefont {Kune\ifmmode~\check{s}\else \v{s}\fi{}}}]{Ikeda_omega0}%
  \BibitemOpen
  \bibfield  {author} {\bibinfo {author} {\bibfnamefont {H.}~\bibnamefont {Ikeda}}, \bibinfo {author} {\bibfnamefont {R.}~\bibnamefont {Arita}},\ and\ \bibinfo {author} {\bibfnamefont {J.}~\bibnamefont {Kune\ifmmode~\check{s}\else \v{s}\fi{}}},\ }\bibfield  {title} {\bibinfo {title} {Phase diagram and gap anisotropy in iron-pnictide superconductors},\ }\href {https://doi.org/10.1103/PhysRevB.81.054502} {\bibfield  {journal} {\bibinfo  {journal} {Phys. Rev. B}\ }\textbf {\bibinfo {volume} {81}},\ \bibinfo {pages} {054502} (\bibinfo {year} {2010})}\BibitemShut {NoStop}%
\end{thebibliography}%
\end{document}